\documentclass[11pt]{article}
\usepackage[margin=1in]{geometry}
\usepackage{amsmath,amssymb,amsthm,booktabs,microtype,float,tikz}
\usepackage[hidelinks,pdfusetitle,pdfauthor={Yusheng Yang, Xuhong Song}]{hyperref}
\usepackage{orcidlink}
\floatstyle{ruled}
\newfloat{algorithm}{tbp}{loa}
\floatname{algorithm}{Algorithm}
\definecolor{plotblue}{HTML}{1D6185}
\definecolor{plotorange}{HTML}{AE4D22}
\newtheorem{proposition}{Proposition}
\newtheorem{theorem}{Theorem}
\newcommand{\F}{\mathbb F_2}
\newcommand{\wt}{\operatorname{wt}}
\newcommand{\nnz}{\operatorname{nnz}}
\newcommand{\GL}{\operatorname{GL}}
\newcommand{\Had}{\mathcal W}
\title{Syndrome Representation Selection for Bit-Flipping in Decoded Quantum Interferometry}
\author{%
  Yusheng Yang\,\orcidlink{0000-0002-3584-4954}%
  \thanks{\href{mailto:yushengyangchem@gmail.com}{yushengyangchem@gmail.com}},
  Xuhong Song\thanks{\href{mailto:songxuhong93@qq.com}{songxuhong93@qq.com}}\\
  \small Arclight Quantum Computing Inc., Beijing, China%
}
\date{}
\begin{document}
\maketitle
\begin{abstract}
In decoded quantum interferometry (DQI), the same bit-flipping rule can
recover different errors when applied to equivalent parity-check matrices.
For binary MAX-XORSAT, an invertible row transformation \(H=UA\)
preserves the code and the number of syndrome qubits. After
measurement, \(x=U^Tx'\) recovers an assignment to the original problem.
If the decoder recovers the same errors on both graphs, the accepted output
distributions agree in these coordinates. In a four-vertex Max-Cut example,
one row addition changes which errors the all-neighbors bit-flipping decoder
(BP1) recovers. Decoding succeeds with probability 75\% on both graphs.
The probability of accepting and sampling an optimum rises from 37.2\% to 45.5\%.
In ideal simulations with 16--24 clauses, selecting by acceptance per
logical gate raises the mean optimum-hit probability by a factor of
1.25--1.67 and the mean optimum-hit probability per gate by a factor
of 1.45--2.14. At 128--512 clauses, we score an accepted sample by
the fraction of clauses it satisfies minus one half, and a rejected
sample by zero. With state-preparation gates excluded,
the gain in mean score per logical gate falls from 6\%
to 2\% as uniform random instances grow. It is roughly threefold on
a synthetic family designed around repeated variable pairs. On three
thresholds of one synthetic automotive program, selecting the sparsest
candidate gives ratios of 0.97--1.07 on the same metric.
\end{abstract}

\section{Introduction}

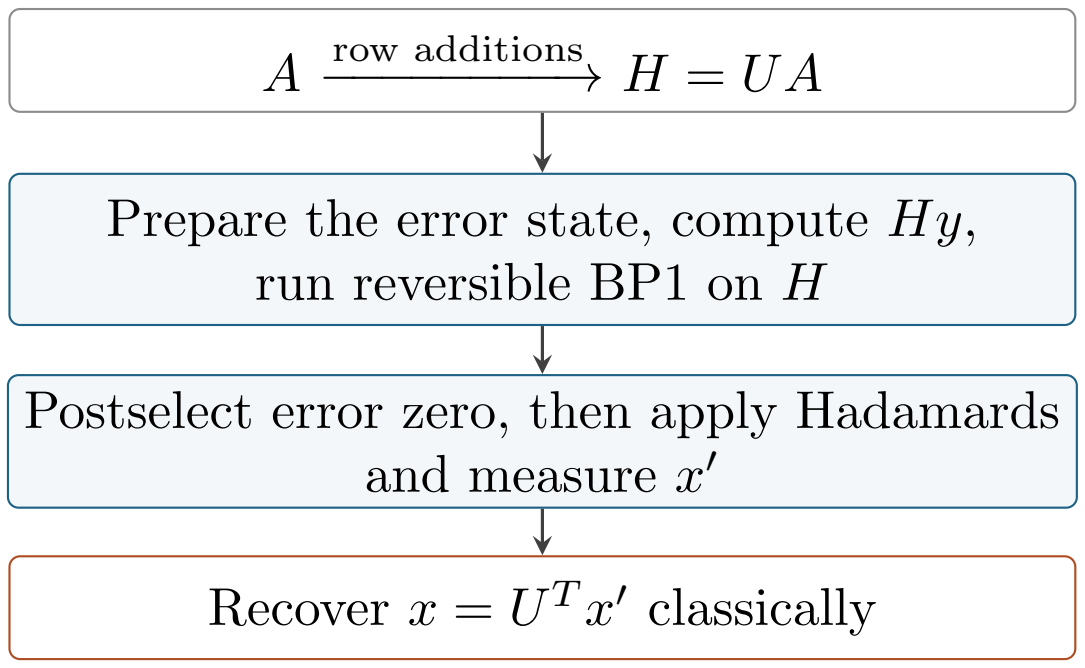
\begin{figure}[tbp]
\centering
\begin{tikzpicture}[
  font=\small,
  head/.style={font=\small\bfseries,anchor=west,inner sep=0pt},
  flowbox/.style={draw=black!45,rounded corners=2pt,align=center,
               minimum width=7.05cm,minimum height=.68cm,inner sep=3pt},
  flow/.style={->,>=stealth,semithick,draw=black!75}]
  \node[head] at (0,0) {Circuit registers};
  \node[head] at (7.2,0) {From checks to an assignment};
  \node[anchor=east,font=\footnotesize,inner sep=0pt] at (6.25,0) {Qubits};
  \foreach \y/\reg/\width in {
    -.70/{Error bits}/{m},
    -1.40/{Syndrome}/{n},
    -2.10/{Flip history}/{Tm},
    -2.80/{Residual syndrome history}/{(T-1)n},
    -3.50/{Reusable scratch}/{\max(0,d_{\max}-2)}} {
    \draw[black!20] (0,\y-.35) -- (6.25,\y-.35);
    \node[anchor=west,inner sep=0pt] at (0,\y) {\reg};
    \node[anchor=east,inner sep=0pt] at (6.25,\y) {\(\width\)};
  }
  \node[flowbox] (matrix) at (10.75,-.68)
    {\(A\) \(\xrightarrow{\text{row additions}}\) \(H=UA\)};
  \node[flowbox,draw=plotblue,fill=plotblue!5,minimum height=1cm] (quantum)
    at (10.75,-1.93) {Prepare the error state, compute \(Hy\),\\
                         run reversible BP1 on \(H\)};
  \node[flowbox,draw=plotblue,fill=plotblue!5] (readout) at (10.75,-3.20)
    {Postselect error zero, then apply Hadamards\\and measure \(x'\)};
  \node[flowbox,draw=plotorange] (recover) at (10.75,-4.30)
    {Recover \(x=U^Tx'\) classically};
  \draw[flow] (matrix) -- (quantum);
  \draw[flow] (quantum) -- (readout);
  \draw[flow] (readout) -- (recover);
\end{tikzpicture}
\caption{Register layout and readout for a selected representation.
For \(m\) clauses, \(n\) variables and \(T\) BP1 rounds, the largest
column weight \(d_{\max}\) of \(H\) determines the scratch requirement.
The circuit clears both histories and the scratch before readout.}
\label{fig:overview}
\end{figure}

Decoded quantum interferometry (DQI) for binary MAX-XORSAT uses a
decoder to prepare samples of assignments to a set of XOR clauses
\cite{jordan2025}. We ask whether the choice of parity checks matters
when the clauses and the decoding rule are fixed. Adding one check
row to another relabels each syndrome. Exactly the same errors are
compatible with the new label as with the old one. After measurement,
a classical change of coordinates maps the sampled assignment back
to the original variables (Fig.~\ref{fig:overview}).

Write \(B\) for the clause-by-variable matrix and \(A=B^T\) for
the parity-check matrix. A sequence of row additions gives \(H=UA\)
with \(U\) invertible over \(\F\). For an error \(y\), the new syndrome
is \(Hy=U(Ay)\). For a measured string \(x'\), the original assignment
is \(x=U^Tx'\), so \(Bx=H^Tx'\) preserves every clause value.
The syndrome register still has one qubit per row. The all-neighbors
bit-flipping decoder (BP1) simultaneously flips each bit that has
at least one incident check and whose incident checks are all
unsatisfied \cite{sabater2025}. Row addition changes these
neighborhoods. It can therefore change which errors BP1 recovers
and which amplitudes interfere in the accepted output. We write
\(P_{\rm acc}\) for the probability that postselection succeeds,
that is, that the error register reads zero after decoding.

Classical iterative decoding has long used equivalent and adaptive
check representations, including graphs with additional redundant
checks \cite{yedidia2002,jiang2006}. In direct DQI, adding a check
requires an extra syndrome qubit. Gaussian elimination to echelon
form also uses invertible row operations, but it can introduce
nonzeros in nonpivot columns. Each added edge costs a syndrome
CNOT and changes a local flip test. We therefore search among
sparse representations. Related changes of variable basis simplify
classical Gibbs sampling for right-invertible XORSAT
\cite[Appendix~A]{zhou2026}.

DQI research includes reversible Gaussian elimination
\cite{patamawisut2025}, coherent BP1 for integer programs
\cite{sabater2025}, gate-budget comparisons \cite{bollmann2026},
spectral kernels \cite{wang2025} and locally quantum decoders
\cite{shutty2026}. Scrambled algebraic codes \cite{mazumder2026},
Max-LINSAT encodings \cite{thelen2026} and the choice of favorable
degree distributions \cite{jordan2025} concern how an instance is
constructed. Here we compare representations of a given instance.
Full-circuit simulations use small instances and ideal logical gate
counts. The larger experiments estimate objective moments.

\paragraph{Contributions.}
\begin{itemize}
\item We give a sufficient condition for decoded-output invariance
under invertible row transformations and exhibit a change in output
distribution at equal acceptance when BP1 recovers different errors.
\item We give an unbiased, at-most-two-query estimator of
acceptance-weighted objective moments for deterministic imperfect
decoders. We use it to evaluate candidate representations on instances
where enumerating output assignments is impractical.
\item We derive BP1 core gate savings for an explicit transformation
on a synthetic clause family designed around repeated variable
pairs. A statistic of local edge reductions distinguishes the
paired and uniform ensembles before decoding.
\item We compare optimum-hit efficiency in small reversible circuits
and moment efficiency at larger sizes. The strongest gains occur in
the constructed paired ensemble. We measure smaller gains on the
uniform ensemble and use a classical min-sum transfer test on one
synthetic industrial encoding.
\end{itemize}

\section{Syndrome coordinates}
\label{sec:equivalence}

Let \(B\in\F^{m\times n}\) describe \(m\) XOR clauses on
\(n\) binary variables, with target \(v\in\F^m\).
The parity-check matrix is \(A=B^T\), with code
\(\ker A\subseteq\F^m\). Write \(a_j\) for column \(j\) of \(A\).
For an assignment \(x\in\F^n\), the fraction of satisfied clauses is
\begin{equation}
 Q_v(x)=1-\frac{\wt(Bx+v)}m
 =\frac12+\frac{1}{2m}\sum_{j=1}^{m}(-1)^{v_j+a_j^Tx}.
 \label{eq:Q}
\end{equation}
Arithmetic on binary vectors and matrices is over \(\F\).
For an integer cutoff \(0\le\ell\le m\), let
\(E_\ell=\{y\in\F^m:\wt(y)\le\ell\}\). Standard DQI prepares
\begin{equation}
 |\psi_v\rangle=\sum_{y\in E_\ell}c_y(-1)^{v^Ty}|y\rangle,
 \qquad c_y=\frac{w_{\wt(y)}}{\sqrt{\binom m{\wt(y)}}},
 \quad \sum_{k=0}^{\ell}w_k^2=1,
 \label{eq:input}
\end{equation}
for real shell weights \(w_k\). A deterministic syndrome
decoder \(D_A:\F^n\to\F^m\) returns an error estimate. Its
reversible implementation uses clean workspace,
giving the basis-state operation
\begin{equation}
 |y\rangle|0\rangle\longmapsto
 |y+D_A(Ay)\rangle|Ay\rangle .
 \label{eq:decode}
\end{equation}
The error register is postselected on zero and the syndrome
register undergoes the Walsh--Hadamard transform
\(\Had=H_2^{\otimes n}\), with \(H_2\) the single-qubit
Hadamard, before measurement \cite{jordan2025}.

\begin{theorem}[Coordinate equivalence]
\label{thm:equivalence}
Let \(U\in\GL(n,2)\) and \(H=UA\in\F^{n\times m}\).
Then \(\ker H=\ker A\) and \(Hy=Uz\) is equivalent to
\(Ay=z\). If \(D_H(s)=D_A(U^{-1}s)\) for every \(s=Hy\) with
\(y\in E_\ell\), the circuit using \(H,D_H\) has the same joint
distribution of acceptance and recovered assignment \(x=U^Tx'\)
as the original circuit,
even with rank-deficient \(A\) or decoding failures.
\end{theorem}
\begin{proof}
The syndrome and kernel equivalences follow by applying
\(U^{-1}\). Define the basis permutation
\(P_U|z\rangle=|Uz\rangle\). The Walsh--Hadamard matrix elements give
\(\Had P_U=P_{U^{-T}}\Had\), since
\(x'^TUz=(U^Tx')^T z\). Under the paired decoder hypothesis
the error register is identical in both circuits, and their
syndrome registers are related by \(P_U\) before \(\Had\).
Hence the final states are related by \(I\otimes P_{U^{-T}}\),
which gives the claimed acceptance and output relation.
Moreover \(H^Tx'=B(U^Tx')\).
\end{proof}

Equality of the recovered-error sets on \(E_\ell\) also suffices
for equality of the accepted output probabilities \(p_H(x;v)=p_A(x;v)\)
in Eq.~\eqref{eq:prob}, even if the decoders differ on failed inputs.
Running BP1 on each Tanner graph can change
the recovered set and hence the output distribution.

The code's minimum distance \(d_{\min}\) and information-theoretic
decoding limits are invariant. Perfect bounded-distance decoders
satisfy the pairing condition on \(E_\ell\) when \(2\ell<d_{\min}\).
To implement \(H\), we use \(\nnz(H)\) CNOT gates on the same
\(n\)-qubit syndrome register. After the final Hadamards and
measurement, we apply \(U^T\) classically.

\section{Accepted-state objective}
\label{sec:score}

For the representation \(H=UA\), let
\[
 S_H=\{y\in E_\ell:D_H(Hy)=y\},\qquad
 q_k=\frac{|\{y\in S_H:\wt(y)=k\}|}{\binom mk}.
\]
In the original syndrome coordinates, write
\[
 b_z(v)=\sum_{\substack{y\in S_H\\Ay=z}}c_y(-1)^{v^Ty}.
\]
Determinism ensures at most one successful error for each
syndrome. After coordinate recovery the unconditional probability
of accepting and observing \(x\) is
\begin{equation}
 p_H(x;v)=\left(2^{-n/2}\sum_z b_z(v)(-1)^{x^Tz}\right)^2,
 \quad P_{\rm acc}=\sum_xp_H(x;v)=\sum_k w_k^2q_k.
 \label{eq:prob}
\end{equation}
Let \(\delta=\sum_{y\in S_A\triangle S_H}c_y^2\) be the probability
that the decoders disagree on whether they recover an error drawn
with weights \(c_y^2\). In common syndrome coordinates, amplitudes
of shared recovered errors cancel when we subtract the states.
At most two terms remain per syndrome, with total squared weight
\(\delta\) before combining terms. For acceptance probabilities
\(P_A\) and \(P_H\), this gives
\[
 |P_H-P_A|\le\delta,\qquad
 \sum_x |p_H(x;v)-p_A(x;v)|
 \le \sqrt{2\delta}\,(\sqrt{P_H}+\sqrt{P_A}).
\]
Shared errors contribute equally to both acceptance probabilities.
The squared norm of the amplitude difference is at most \(2\delta\)
by \((a-b)^2\le 2(a^2+b^2)\) in each syndrome. The Walsh--Hadamard
transform preserves this norm. Factoring the difference of squared
output amplitudes and applying Cauchy--Schwarz gives the second bound.

Define the optimum-hit probability \(p_{\rm opt}\) by summing
\(p_H\) over optimal assignments. For \(p_{\rm opt}>0\),
independent attempts costing \(G\) gates each use \(G/p_{\rm opt}\)
gates on average through the first optimal sample.
A quantity accessible on larger instances is
the acceptance-weighted excess satisfaction
\[
 J(H,v)=\sum_x p_H(x;v)(Q_v(x)-1/2).
\]
For \(P_{\rm acc}>0\) the conditional mean satisfaction is
\(1/2+J/P_{\rm acc}\).

\begin{proposition}[First moment]
\label{prop:moment}
For fixed \(H,D_H\) and shell weights \(\boldsymbol{w}=(w_0,\ldots,w_\ell)\),
\begin{equation}
 J(H,v)=\frac1{2m}\sum_j(-1)^{v_j}\sum_z b_z(v)b_{z+a_j}(v).
 \label{eq:moment}
\end{equation}
\end{proposition}
\begin{proof}
Insert Eq.~\eqref{eq:prob} into the definition of \(J\)
and use Eq.~\eqref{eq:Q}. Orthogonality retains the
pairs with \(Ay+Ay'=a_j\), giving the stated sum over syndromes.
\end{proof}
This identity specializes the accepted-state analysis
of \cite{jordan2025,gao2026,apte2026}. It shows how \(J\)
depends on which errors the decoder recovers.

\begin{figure}[htbp]
\centering
\input{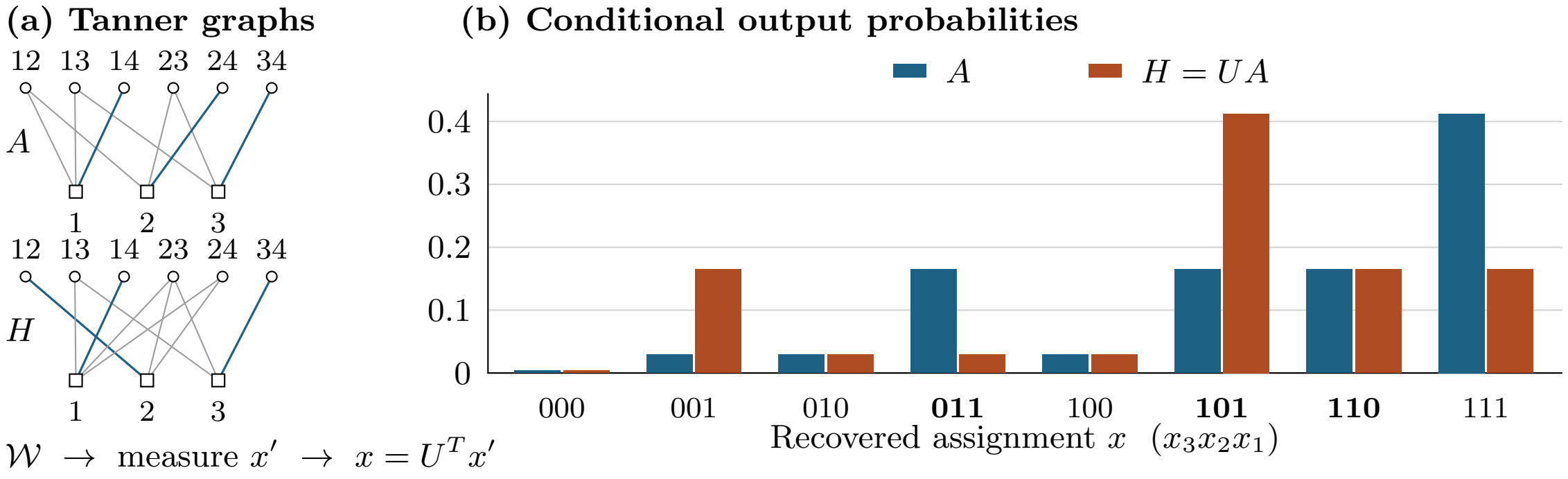}
\begin{tikzpicture}[font=\footnotesize]
  \newcommand{\tannergraph}[3]{%
    \begin{scope}[yshift=#1]
      \node[anchor=west] at (-.33,0) {#2};
      \foreach \j/\i/\hit in #3 {
        \ifnum\hit=1
          \draw[plotblue,semithick] ({.47*(\j-1)},.51) -- ({.48+.68*(\i-1)},-.48);
        \else
          \draw[black!38] ({.47*(\j-1)},.51) -- ({.48+.68*(\i-1)},-.48);
        \fi
      }
      \foreach \j/\edge in {0/12,1/13,2/14,3/23,4/24,5/34} {
        \filldraw[fill=white] ({.47*\j},.51) circle (1.4pt);
        \node[above=1pt] at ({.47*\j},.51) {\scriptsize\(\edge\)};
      }
      \foreach \i in {1,2,3} {
        \filldraw[fill=white] ({.42+.68*(\i-1)},-.54) rectangle ++(.12,.12);
        \node[below=2pt] at ({.48+.68*(\i-1)},-.48) {\scriptsize\(\i\)};
      }
    \end{scope}
  }
  \node[anchor=west,font=\footnotesize\bfseries] at (-.33,1.47) {(a) Tanner graphs};
  \tannergraph{.33cm}{\(A\)}{\EdgesNative}
  \tannergraph{-1.47cm}{\(H\)}{\EdgesChanged}
  \node[anchor=west] at (-.33,-2.63)
    {\(\Had\ \to\ \text{measure }x'\ \to\ x=U^Tx'\)};
  \begin{scope}[xshift=4.54cm,yshift=-1.88cm,x=1.26cm,y=6cm]
    \node[anchor=west,font=\footnotesize\bfseries] at (-.42,.558)
      {(b) Conditional output probabilities};
    \foreach \value in {0,.1,.2,.3,.4} {
      \draw[black!17] (-.1,\value) -- (8.04,\value);
      \node[anchor=east] at (-.12,\value) {\pgfmathprintnumber[fixed]{\value}};
    }
    \draw (-.1,.445) -- (-.1,0) -- (8.04,0);
    \foreach \i/\bits/\a/\h/\optimal in \OutputBars {
      \fill[plotblue] ({\i+.10},0) rectangle ({\i+.45},\a);
      \fill[plotorange] ({\i+.47},0) rectangle ({\i+.82},\h);
      \ifnum\optimal=1
        \node[below=3pt,font=\scriptsize\bfseries] at ({\i+.46},0) {\bits};
      \else
        \node[below=3pt,font=\scriptsize] at ({\i+.46},0) {\bits};
      \fi
    }
    \fill[plotblue] (2.97,.47) rectangle ++(.25,.021);
    \node[anchor=west] at (3.26,.48) {\(A\)};
    \fill[plotorange] (4.45,.47) rectangle ++(.25,.021);
    \node[anchor=west] at (4.74,.48) {\(H=UA\)};
    \node at (3.97,-.106) {Recovered assignment \(x\) \(\ (x_3x_2x_1)\)};
  \end{scope}
\end{tikzpicture}
\caption{\(K_4\) with the all-ones target after one BP1 round at \(\ell=1\).
Circles are error coordinates labeled by graph edges and squares
are checks. Blue Tanner edges mark recovered single errors.
Both representations accept with probability 0.75, with recovery
disagreement \(\delta=1/6\). Bold assignments
are optimal. Their total probability rises from 0.496 to 0.607
conditional on acceptance, corresponding to 0.372 and 0.455 per
circuit attempt. The conditional distributions have total
variation distance 0.383.}
\label{fig:k4}
\end{figure}

For illustration, fix the fourth vertex of \(K_4\) to zero,
use edge order \(12,13,14,23,24,34\), and maximize the cut.
With \(v=(1,\ldots,1)\in\F^6\), \(\ell=1\), \(w_0=w_1=1/\sqrt 2\), take
\[
 A=\begin{pmatrix}1&1&1&0&0&0\\1&0&0&1&1&0\\0&1&0&1&0&1\end{pmatrix},
 \qquad U=\begin{pmatrix}1&1&0\\0&1&0\\0&0&1\end{pmatrix}.
\]
Here \(U\) adds the second check to the first. For an error at
position 1, the native syndrome is \((1,1,0)^T\). Positions
1, 3 and 5 have all their incident checks unsatisfied, so a
synchronous BP1 round flips all three and fails to recover this
single error. The transformed syndrome is \((0,1,0)^T\).
Only position 1 passes the flip test on the transformed graph.
Over all six single errors, one round recovers positions
\(3,5,6\) for \(A\) and \(1,3,6\) for \(UA\)
(Sec.~\ref{sec:circuit}). Both recover the zero error, giving
\(P_{\rm acc}=0.75\) with \(\delta=1/6\). The exact optimum-hit probabilities
are \(0.371843\) and \(0.455176\), respectively. The total
variation distance of the conditional output distributions is
\(0.383277\) (Fig.~\ref{fig:k4}).

\section{A two-query estimator of objective moments}
\label{sec:sampling}

For integer \(r\ge0\) let \(M_r(H,v)=\sum_xp_H(x;v)Q_v(x)^r\).
In particular, \(M_0=P_{\rm acc}\) and \(M_1=J+P_{\rm acc}/2\).
Gil-Fuster et al.\ express low-order moments of the ideal DQI
distribution through binomial moments under a code-distance
condition \cite[Theorem~3]{gilfuster2026}. Here the moments are
weighted by the probability of postselection. The estimator queries
the actual decoder at two syndromes at most and tests for successful
recovery of each partner. The query and second-moment bounds apply
to arbitrary deterministic decoders and moment orders, including
instances with decoding failures and low-weight syndrome collisions.

Draw \(Y=y\) with probability \(c_y^2\). Independently draw
\(r\) uniform indices \(j_t\in[m]\) and uniform bits \(b_t\).
Set \(e=\sum_{t=1}^r b_t e_{j_t}\), with \(e_j\) the
unit vector in error coordinates.

\begin{theorem}[Two-query moment estimator]
\label{thm:estimator}
Compute \(s=Hy\). If \(D_H(s)\ne y\), return \(Z_r=0\).
Otherwise compute \(y'=D_H(s+He)\). Return zero if
\(y'\notin E_\ell\) or \(Hy'\ne s+He\); otherwise return
\begin{equation}
 Z_r=\frac{c_{y'}}{c_y}(-1)^{v^T(y+y'+e)} .
 \label{eq:estimator}
\end{equation}
Errors with \(c_y=0\) have zero sampling probability.
Then \(\mathbb E Z_r=M_r\) and
\(\mathbb E Z_r^2\le P_{\rm acc}\le1\).
\end{theorem}
\begin{proof}
The indicator for a satisfied clause is
\((1+(-1)^{v_j+a_j^Tx})/2\), so
\(Q_v(x)^r=\mathbb E_e(-1)^{v^Te+x^TAe}\).
For fixed \(e\), orthogonality and Eq.~\eqref{eq:prob} give
\[
 \sum_x p_H(x;v)(-1)^{v^Te+x^TAe}
 =\sum_{\substack{y,y'\in S_H\\Ay'=Ay+Ae}}
 c_yc_{y'}(-1)^{v^T(y+y'+e)}.
\]
If the returned \(y'\) lies in \(E_\ell\) and \(Hy'=s+He\),
then determinism gives \(D_H(Hy')=D_H(s+He)=y'\).
Thus the second decoder query and the two checks suffice to
identify the unique successful partner when one exists.
Averaging Eq.~\eqref{eq:estimator}
with probability \(c_y^2\) gives this expression, then
averaging over \(e\) gives \(M_r\). For fixed \(e\), the
partner map is injective because syndrome translation is
bijective and each syndrome has at most one successful
error. Thus
\[
 \mathbb E[Z_r^2\mid e]=
 \sum_{\substack{y\in S_H,\ c_y\ne0\\y'\in S_H,\ Hy'=Hy+He}}c_{y'}^2
 \le\sum_{y'\in S_H}c_{y'}^2=P_{\rm acc}.
\]
\end{proof}

For \(J\), draw \(e=e_j\) uniformly over unit vectors and
multiply Eq.~\eqref{eq:estimator} by \(1/2\). Both the second
moment and variance of the resulting \(Z_J\) are at most
\(P_{\rm acc}/4\).
Appendix~\ref{app:precision} bounds the sample size for comparing a
fixed pool to a prescribed additive accuracy.
The experiments use ordinary sample means with common random numbers.

If the highest attainable quality is \(Q_{\max}>0\) and the
next lower quality is \(Q_<\), then
\[
 0\le Q_{\max}^{-r}M_r-p_{\rm opt}
 \le P_{\rm acc}(Q_</Q_{\max})^r.
\]
If all assignments are optimal the difference is zero.
Large \(r\) emphasizes the upper tail, while the normalization
amplifies statistical error and requires \(Q_{\max}\), which is
generally unknown on unsolved instances. We use the unnormalized
\(M_4\) for ranking.
We verify the estimator by exact summation for \(r=1,2,4,8\)
on small matrices with dependent checks and collisions.

\section{Reversible BP1 and costs}
\label{sec:circuit}

Let \(N(j)=\{i:H_{ij}=1\}\). The all-neighbors bit-flipping
rule \cite{sabater2025} has the syndrome-only form
\[
 s_0=Hy,\qquad b_{t,j}=\bigwedge_{i\in N(j)}s_{t,i},\qquad
 s_{t+1}=s_t+Hb_t,\qquad D_H(s_0)=\sum_{t=0}^{T-1}b_t.
\]
For \(N(j)=\varnothing\) we set \(b_{t,j}=0\).
The updates within a round are simultaneous, and zero residual
syndrome is a fixed point.

The circuit in Fig.~\ref{fig:overview} computes \(Hy\), then each \(b_t\) in
a fresh register using controlled NOTs. It computes \(s_{t+1}\)
from \(s_t,b_t\) for all rounds except the last, XORs the
flip history into the original error register, and reverses
the history computation. The initial syndrome is preserved
and all workspace is clean. For \(d_j=|N(j)|\ge2\) an AND
uses \(2d_j-3\) Toffoli gates and \(d_j-2\) reusable clean
scratch qubits. For \(d_j=1\) it uses one CNOT.
The emitted CNOT/Toffoli network gives logical gate and qubit
counts before physical routing or fault-tolerant synthesis. Let
\(N_+=|\{j:d_j>0\}|\) and \(N_1=|\{j:d_j=1\}|\) count columns of
positive and unit weight, respectively. The counts are
\begin{align}
 G_{\rm CX}&=\nnz(H)+2(T-1)(n+\nnz(H))+2TN_1+TN_+,\\
 G_{\rm CCX}&=2T\sum_{j:d_j\ge2}(2d_j-3),\\
 N_{\rm core}&=m+n+Tm+(T-1)n+\max(0,\max_jd_j-2).
 \label{eq:resources}
\end{align}
For a specified relative Toffoli cost \(\gamma\) we use
\[
 G_\gamma=G_{\rm CX}+\gamma G_{\rm CCX}+n+\wt(v).
\]
The last two terms count the final Hadamards and phase gates.
The logical core model excludes state preparation. We use \(\gamma=1,T=3\)
unless indicated otherwise. The column-weight cap of five gives
all candidates a common budget of three reusable scratch qubits.
Each circuit uses \(\max(0,\max_j d_j-2)\) of these qubits.
In Table~\ref{tab:measurement}, the selected circuit uses one or
two more scratch qubits than the native circuit in 75 of 120 pairs.
Gate counts are checked against emitted CNOT/Toffoli networks,
and the clean-ancilla map is tested exhaustively on small inputs.

\paragraph{State preparation for the circuit experiment.}
B\"artschi and Eidenbenz give ancilla-free circuits for fixed-weight
Dicke states and discuss preparation of general symmetric states
\cite{bartschi2019}. Our circuit prepares a weighted superposition
of the weight-0, weight-1 and weight-2 Dicke states by reusing two
syndrome qubits as a binary weight counter. With positions numbered
from zero, let \(k\) be the weight of the prefix before
position \(j\). The probability of setting the next bit to
one conditional on that prefix is
\[
 t_{j,k}=
 \frac{\sum_{h=0}^{2}\binom{m-j-1}{h-k-1}\alpha_h^2}
      {\sum_{h=0}^{2}\binom{m-j}{h-k}\alpha_h^2},
\]
where out-of-range binomial coefficients vanish and
\(\alpha_h=w_h/\sqrt{\binom mh}\).
A rotation \(R_y(2\arcsin\sqrt{t_{j,k}})\) controlled by the
counter followed by a controlled increment prepares this
conditional distribution coherently. We use a two-bit
Gray-code multiplexor (four rotations and four CNOTs per
position), set the rotation to zero on unreachable counter
states, and reverse all increments after preparation.
This erases the counter, leaving the positive amplitudes in
Eq.~\eqref{eq:input} before application of the phase gates.
The preparation uses at most \(12m\) logical gates, with
arbitrary \(R_y\) rotations counted as single gates.
For the circuit experiment below we count all emitted gates,
including state preparation, in \(G_{\rm full}\).
For general \(\ell\), the same construction multiplexes over
\(2^{\lceil\log_2(\ell+1)\rceil}\) counter states. With logarithmic
work space for reversible increments, it uses
\(O(m(\ell+1))\) logical gates before rotation synthesis.
The \(G_1\) comparisons at larger \(\ell\) omit this preparation
cost, which enters the end-to-end resource comparison.

\section{Exploiting repeated variable pairs}

To isolate the effect of repeated variable pairs, we construct a
synthetic three-variable XOR family and partition the variables
into disjoint pairs. Each clause
contains both members of one pair and one variable outside it.
The following construction quantifies representation freedom
in this family.

\begin{proposition}
\label{prop:paired}
For even \(n\) in this family, there exists an invertible row transformation with
\(\nnz(H)\le 5m/2\) and all column weights between two and four.
For the BP1 core circuit with \(\gamma=1\), the transformation
saves at least \((6T-1)m/2\) gates.
\end{proposition}
\begin{proof}
For each pair \(p=\{i,j\}\), let \(t_p\) be its number of
joint occurrences and \(s_i,s_j\) the counts as the single
outside variable. Adding one row to the other saves
\(t_p-s_{\rm source}\) nonzeros. Choose the source with fewer
single occurrences and apply the move if its saving is positive.
Disjoint moves commute, giving total saving at least
\(\sum_p(t_p-\min(s_i,s_j))\ge m/2\), because both the
joint and singleton counts sum to \(m\).
Each clause contributes nonzero bits in two distinct pairs,
each of weight one or two. With every \(d_j\ge2\),
the core formula simplifies to
\(G_1=(6T-1)\nnz(H)+(2T-1)n-5Tm+\wt(v)\), giving the result.
\end{proof}
This is a resource guarantee for the specified circuit.
The associated decoder performance is evaluated below.

\section{Numerical results}
\label{sec:experiments}

\paragraph{Choosing a representation.}
First, on the native matrix, find the best admissible single row
addition for each target row. Sum the positive savings and divide by
the total number of nonzeros. Second, use this diagnostic to judge
whether a longer search is worthwhile. Our guided search includes
greedy row additions that reduce the number of nonzeros and keeps
every column weight at most five. The full-circuit and larger synthetic
experiments use the guided search at every diagnostic score. Third, rank the candidates, including
the native matrix, by acceptance per logical gate. Fourth, on an
accepted run, convert the measured string \(x'\) to \(x=U^Tx'\)
classically. Table~\ref{tab:overview} summarizes the results. Repeated variable pairs provide many opportunities for
these moves in the constructed family. On the larger uniform
instances both the diagnostic and the observed gain decline with size.

\begin{table}[htbp]
\centering
\caption{Performance relative to the native matrix. Ranges span point estimates
across synthetic group sizes or three thresholds of one automotive program.
Synthetic rows use acceptance per gate to select a matrix. Automotive
rows use the sparsest candidate. The last row reports percentage points (pp).
Pointwise intervals appear in Tables~\ref{tab:measurement},
\ref{tab:multistep-large} and~\ref{tab:industry}.}
\label{tab:overview}
\small
\begin{tabular}{@{}l r l r@{}}
\toprule
Setting & Clauses \(m\) & Metric & Selected versus native\\
\midrule
Full circuit, uniform & 16--24 & \(p_{\rm opt}/G_{\rm full}\) & \(1.45\text{--}1.57\times\)\\
Full circuit, paired  & 16--24 & \(p_{\rm opt}/G_{\rm full}\) & \(1.70\text{--}2.14\times\)\\
BP1 core, uniform & 128--512 & \(J/G_1\) & \(1.02\text{--}1.06\times\)\\
BP1 core, paired & 128--512 & \(J/G_1\) & \(3.08\text{--}3.25\times\)\\
Automotive, BP1 & 1001 & \(J/G_1\) & \(0.97\text{--}1.07\times\)\\
Automotive, min-sum & 1001 & \(P_{\rm acc}\) & \(+2.8\) to \(+3.1\) pp\\
\bottomrule
\end{tabular}
\end{table}

\subsection{Protocol}

In each synthetic family we sample \(m=2n\) distinct clauses uniformly
without replacement and draw the target uniformly from \(\F^m\).
The uniform family admits all variable triples. The paired family
admits the triples described in Proposition~\ref{prop:paired}.
We compare selectors within common pools of one-step proposals and
random walks. Guided pools also include sparsity descents
(Appendix~\ref{app:candidate-generation}).
The column-weight cap of five limits each BP1 flip AND to
seven Toffoli gates and three reusable scratch qubits
(Sec.~\ref{sec:circuit}).
For each candidate we compare edge count, \(P_{\rm acc}/G_1\),
\(J/G_1\), and \(M_4/G_1\). An exact \(p_{\rm opt}/G_1\)
selector serves as a small-instance oracle.
We take the shell weights from the normalized positive principal
eigenvector of the tridiagonal matrix for binary DQI
\cite[extended version, Eq.~(70)]{jordan2025}.
Within each instance, the BP1 representations share the same shell
cutoff \(\ell\), weights and round count \(T=3\) to isolate the
effect of representation at a fixed decoder setting.

For the small-instance selector diagnostics, we enumerate errors
and assignments at \(n=8,10,12\) and \(\ell=2\), with 20 matrices
per size and family and one target per matrix. The uniform family
uses one-step proposals and random walks, and the paired family
also uses guided descents. Sampled selectors use 512 trials.
Acceptance-based scoring uses two independent errors per trial,
matching the maximum decoder-call budget of each moment criterion.

The full-circuit experiment (Table~\ref{tab:measurement}) uses
an independent set of 20 matrices per size and family at the same
small sizes, with guided pools for both families.

The larger synthetic experiment (Table~\ref{tab:multistep-large})
also uses guided pools for both families, with 20 matrices per
size and family. We use the cutoff
\(\ell=\operatorname{round}(\sqrt{m}/2)\), giving \(6,8,11\)
at \(m=128,256,512\), respectively. This common schedule lets the
maximum error weight grow with instance size while keeping the errors
sparse. The corresponding fractions \(\ell/m\) fall from 4.7\% to 2.1\%.
We use the same prefactor for every matrix and representation.
We rank candidates by each decoder-based
criterion using 512 training samples and rerank a shortlist of
eight, including the native matrix, on 2,048 separate refinement
samples. Candidates within a stage share the same random draws.
An independent bank of 10,000 samples evaluates the selected
representations, and a separate bank of 2,000 errors measures
recovery at weight \(\ell\). The independent evaluation avoids
reusing the scores that selected the candidates. Paired bootstrap
intervals use 4,000 resamples of whole matrices and describe the performance
of the specified selection rules. The intervals are pointwise
across the reported comparisons.

\subsection{Small-instance selector diagnostics}

On small instances, selection by exact \(P_{\rm acc}/G_1\) gives
higher mean \(p_{\rm opt}/G_1\) in all six groups when the pool
allows sequences of row additions than when it allows at most one
addition (Table~\ref{tab:multistep-exact}). As a retrospective check, we
compute Spearman rank correlations across candidates within each
instance using exact scores, then average over matrices in each
size and family.
Across the six groups, the mean correlations with
\(p_{\rm opt}\) are 0.601--0.755 for \(J\) and 0.516--0.615
for \(P_{\rm acc}\). Dividing each score by \(G_1\) gives
correlations of 0.681--0.851 and 0.640--0.798, respectively
(Table~\ref{tab:selector-ranks}).
Selecting by exact \(J/G_1\) improves
mean optimum-hit probability per core gate by 9.6\% over
acceptance-cost selection on the uniform family at \(n=8\)
(pointwise 95\% paired bootstrap ratio \(1.096\;[1.002,1.231]\)).
At \(n=10,12\) the point estimates are about 1\% lower
than for acceptance-cost selection in that family.
With 512 samples, root mean squared errors are 0.009--0.015
in \(J\) and 0.016--0.022 in \(M_4\). These errors are on an
absolute scale. As in the analysis following Theorem~\ref{thm:estimator},
ordering candidates requires additive errors small relative to the gaps.

\subsection{Full-circuit simulations}
\label{sec:measurement}

We select from each guided pool by exact \(P_{\rm acc}/G_{\rm full}\)
over low-weight errors before computing the optimum or the output
probabilities. The baseline uses the native matrix and identical
state preparation, shell weights, and three BP1 rounds.
We simulate the emitted gate sequence, starting from the
all-zero state. The simulation checks the prepared amplitudes
and the reset of all work qubits. It postselects the error
register and applies the final syndrome Hadamards; measuring
the error register first is equivalent because the registers
are disjoint. The recovered probabilities agree with
Eq.~\eqref{eq:prob} to \(10^{-10}\). We compute \(p_{\rm opt}\)
by summing the simulated Born probabilities of all accepted optimal
assignments. The circuit includes state preparation, phase
encoding, syndrome multiplication, reversible BP1 and
Hadamards. Each logical gate has unit cost.

\begin{table}[htbp]
\centering
\caption{Exact Born probabilities from ideal gate-level simulations
on 20 matrices per group. The unconditional \(p_{\rm opt}\) is the
joint probability of acceptance and an optimum. The hit ratio divides
the unrounded mean \(p_{\rm opt}\) for \(H\) by that for \(A\). The last column reports
\(\langle p_{\rm opt}/G_{\rm full}\rangle_H/
\langle p_{\rm opt}/G_{\rm full}\rangle_A\),
where means are across matrices and \(G_{\rm full}\) includes all
logical gates per attempt. The 95\% bootstrap interval resamples
matched native (\(A\)) and selected (\(H\)) representations.}
\label{tab:measurement}
\vspace{.4em}
\small
\setlength{\tabcolsep}{5pt}
\begin{tabular}{lr rrr rr l}
\toprule
&&\multicolumn{3}{c}{Optimum-hit probability}&
\multicolumn{2}{c}{Full gates}&\\
\cmidrule(lr){3-5}\cmidrule(lr){6-7}
Family & \(n\)&\(A\) (\%)&\(H\) (\%)&Hit ratio&\(A\)&\(H\)&Efficiency ratio\\
\midrule
Uniform & 8 & 4.18 & 5.21 & 1.25 & 816 & 699 & 1.45 [1.31, 1.60] \\
Uniform & 10 & 1.67 & 2.37 & 1.42 & 1021 & 925 & 1.57 [1.42, 1.76] \\
Uniform & 12 & 0.63 & 0.86 & 1.38 & 1225 & 1124 & 1.51 [1.37, 1.66] \\
Paired & 8 & 4.33 & 5.81 & 1.34 & 816 & 644 & 1.70 [1.56, 1.88] \\
Paired & 10 & 1.72 & 2.75 & 1.60 & 1021 & 798 & 2.05 [1.85, 2.29] \\
Paired & 12 & 0.66 & 1.11 & 1.67 & 1224 & 967 & 2.14 [1.96, 2.36] \\
\bottomrule

\end{tabular}
\end{table}

Across the six groups in Table~\ref{tab:measurement}, the mean
optimum-hit probability rises by a factor of 1.25--1.67 before gate normalization.
Full-gate efficiency improves in 116 of 120 individual instances.
For \(n=12\) in the paired family the optimum-hit probability
increases from 0.66\% to 1.11\%, and total logical gates decrease
from 1,224 to 967 on average. The efficiency ratio is
2.14 [1.96, 2.36]. Assigning costs of five to Toffoli and ten
to \(R_y\) changes the six ratios to 1.50--2.25, preserving
the group-level improvement under this illustrative model.

As a reproducible example, the first paired \(n=8\) instance
(seed 21361208) has optimum 13 out of 16 clauses. An accepted
syndrome-register measurement yields
\(x'=\mathtt{10111110}\) with the selected representation.
Classical recovery gives \(x=U^Tx'=\mathtt{10100110}\)
(both bit strings list coordinates from 8 down to 1),
which satisfies 13 clauses. In 20,000 simulated shots per circuit,
the native circuit yields 342 optimum hits and the transformed
circuit 392, using 815 and 662 gates per shot, respectively. Both use 89
logical qubits.

\subsection{Larger instances}

\begin{table}[!ht]
\centering
\caption{Guided search by acceptance per core gate, with original
(\(A\)) and selected (\(H\)) representations. The last column is
the ratio of mean \(J/G_1\) across matrices and its 95\%
paired bootstrap interval.}
\label{tab:multistep-large}
\small
\begin{tabular}{lr rr rr @{\hspace{1.8em}}l}
\toprule
& &\multicolumn{2}{c}{Acceptance}&\multicolumn{2}{c}{Core gates}&\\
\cmidrule(lr){3-4}\cmidrule(lr){5-6}
Family & \(m\) & \(A\)&\(H\)&\(A\)&\(H\)&\(J/G_1\) ratio\\
\midrule
Uniform & 128 & 0.337 & 0.350 & 4993 & 4923 & 1.06 [1.04, 1.09] \\
Uniform & 256 & 0.335 & 0.342 & 9985 & 9905 & 1.04 [1.03, 1.04] \\
Uniform & 512 & 0.311 & 0.315 & 19970 & 19882 & 1.02 [1.01, 1.03] \\
Paired & 128 & 0.231 & 0.399 & 4993 & 3453 & 3.08 [2.98, 3.20] \\
Paired & 256 & 0.214 & 0.399 & 9986 & 6885 & 3.24 [3.11, 3.37] \\
Paired & 512 & 0.195 & 0.388 & 19968 & 13705 & 3.25 [3.13, 3.37] \\
\bottomrule

\end{tabular}
\end{table}

In the paired ensemble, the selected-to-native ratio of mean \(J/G_1\)
ranges from 3.08 to 3.25 (Table~\ref{tab:multistep-large}).
At \(m=512\), mean acceptance rises from 0.195 to 0.388, while
mean core cost falls from 19,968 to 13,705 gates. Among accepted
outputs the estimated satisfaction fraction, computed as
\(1/2+J/P_{\rm acc}\) within each matrix and then averaged, rises
from 0.594 to 0.605. The selected graph has a mean of 68 four-cycles, down from
1,026, and weight-11 recovery rises from 0.044 to 0.183.
For an erroneous column \(j\), BP1 blocks its first-round flip
if any adjacent check is hit by an odd number of other errors.
In a uniform weight-\(k\) error conditioned on including \(j\),
the expected number of other errors incident to check \(i\) is
\((k-1)(\wt(r_i)-1)/(m-1)\). An odd count is at least one, so
this expectation bounds the probability of cancellation at check
\(i\). The union bound over adjacent checks gives an upper bound
on the probability of a blocked flip. For each pair used in the
explicit construction, the row addition eliminates one neighbor
from the jointly occurring columns and reduces the target row
weight by \(t_p-s_{\rm source}\). In the guided search results,
the mean column degree falls from 3 to 2.26, and the mean of
\(\sum_{i\in N(j)}(\wt(r_i)-1)\) falls from 17.95 to 10.28,
giving mean upper bounds of 0.351 and 0.201 at weight 11.
Replaying the weight-11 validation errors, the fraction of error
bits flipped in round one increases from 76.7\% to 82.7\%,
and false flips per error pattern decrease from 4.00 to 2.82.
The reduction in four-cycles also removes short feedback paths
through shared checks. At this size, guided
search uses only the matrix to generate candidates and achieves
higher mean acceptance (0.388 versus 0.377) and fewer mean
core gates (13,705 versus 13,792) than the construction supplied
with the true pairs.

In the uniform ensemble the same ratio declines
from 1.06 to 1.02. Repricing the same circuits with a Toffoli cost
of five gives \(J/G_5\) ratios of 3.66--3.87 for the paired
ensemble and 1.02--1.07 for the uniform ensemble.
In the small uniform circuits, each column
occupies 25--37.5\% of the rows. For two distinct uniform
three-variable columns, the probability of sharing two checks
is \(3(n-3)/(\binom n3-1)=O(n^{-2})\). With \(m=2n\),
the expected number of four-cycles stays bounded, so only
an \(O(n^{-1})\) expected fraction of columns take part in them.
Opportunities to use repeated local overlap therefore diminish
with size. The full-circuit and core experiments also measure
different outcomes and use different relative error weights.

Theorem~\ref{thm:estimator} supplies the \(J/G_1\) estimates
in Tables~\ref{tab:multistep-large} and~\ref{tab:industry} from
independent validation draws without enumerating \(2^n\)
assignments. Within the search, its single-candidate standard
error for \(J\) is at most \(\sqrt{P_{\rm acc}/(4N)}\), or about
0.013 at \(P_{\rm acc}=0.35\) for \(N=512\), and 0.0065 at
\(N=2048\). This scale is comparable to the measured
512-sample error for \(J\). Common draws can improve the
precision of differences between candidates. Large differences
in acceptance or cost give the simpler criteria a strong signal,
while resolving small moment differences requires more precision.
Figure~\ref{fig:k4} illustrates why the distribution can matter
when acceptance alone ties.
Across the six groups, the largest relative difference in mean
\(J/G_1\) or \(M_4/G_1\) between the acceptance-cost selector and
the edge-count or moment-based selectors is about 3\%
(Table~\ref{tab:multistep-comparison}).

We estimate the recovery disagreement \(\delta\) between the
native and acceptance-cost-selected representations by replaying
the paired validation errors. The group means are 0.50--2.23\%
for the uniform ensemble and 23.97--26.64\% for the paired
ensemble. This quantifies how often changing the graph changes
BP1's recovery decision on the input error distribution.

\begin{figure}[tbp]
\centering
\input{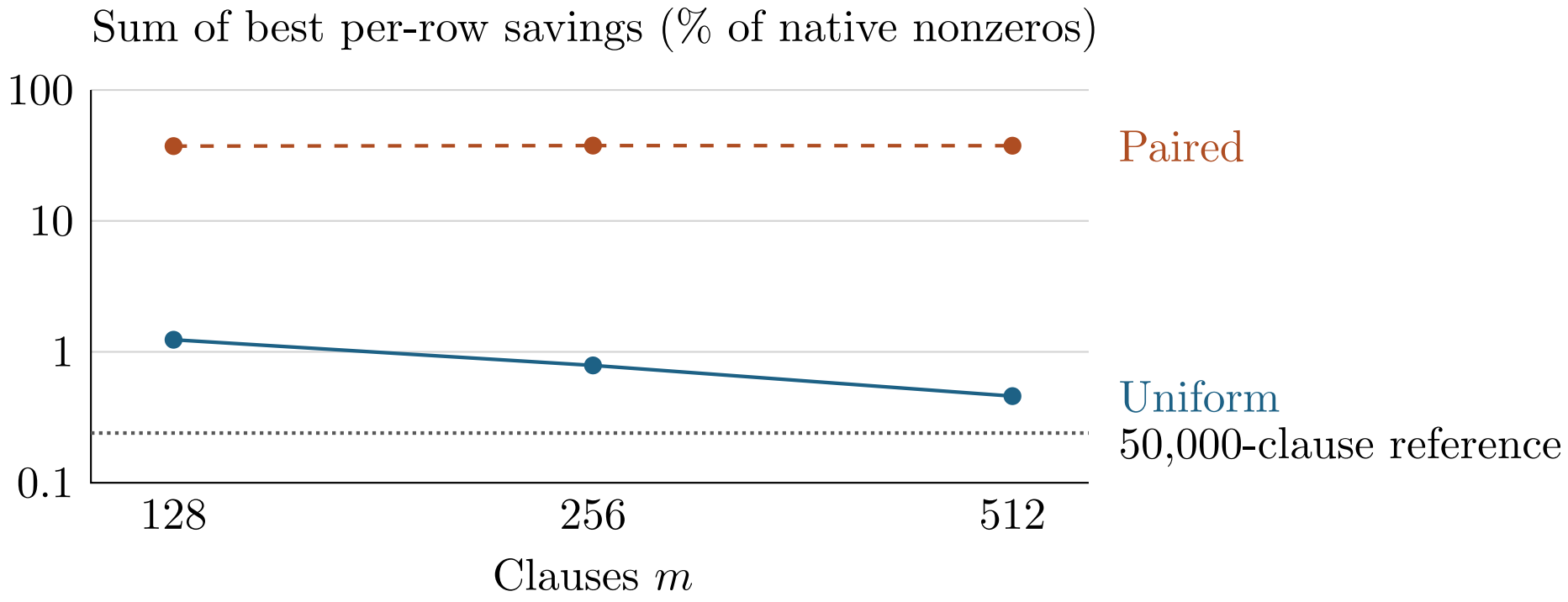}
\begin{tikzpicture}[font=\small]
  \def\savingsy#1{1.03*log10(#1/.1)}
  \node[anchor=south west,inner sep=0pt] at (0,3.38)
    {Sum of best per-row savings (\% of native nonzeros)};
  \foreach \tick in {.1,1,10,100} {
    \pgfmathsetmacro{\yy}{\savingsy{\tick}}
    \draw[black!17] (0,\yy) -- (7.85,\yy);
    \node[anchor=east] at (0,\yy) {\pgfmathprintnumber[fixed]{\tick}};
  }
  \draw (0,3.09) -- (0,0) -- (7.85,0);
  \foreach \index/\clauses/\value in \SavingsUniform {
    \node[below] at ({3.3*\index-2.65},0) {\clauses};
  }
  \node at (3.95,-.72) {Clauses \(m\)};
  \newcommand{\plotfamily}[4]{%
    \foreach \i/\m/\value [remember=\xx as \prevx,remember=\yy as \prevy] in #1 {
      \pgfmathsetmacro{\xx}{3.3*\i-2.65}
      \pgfmathsetmacro{\yy}{\savingsy{\value}}
      \ifnum\i>1
        \draw[#2,thick,#3] (\prevx,\prevy) -- (\xx,\yy);
      \fi
      \fill[#2] (\xx,\yy) circle (2pt);
      \ifnum\i=3
        \node[anchor=west,text=#2] at (7.95,\yy) {#4};
      \fi
    }
  }
  \plotfamily{\SavingsUniform}{plotblue}{solid}{Uniform}
  \plotfamily{\SavingsPaired}{plotorange}{dashed}{Paired}
  \pgfmathsetmacro{\referenceheight}{\savingsy{\ReferenceSavings}}
  \draw[black!65,thick,densely dotted] (0,\referenceheight) -- (7.85,\referenceheight);
  \node[anchor=west] at (7.95,{\referenceheight-.11}) {50,000-clause reference};
\end{tikzpicture}
\caption{Local sparsification opportunities before decoding, on a logarithmic
scale. Each point averages 20 matrices. For each target row we count
its best admissible single addition on the native matrix. The dotted
line gives the same statistic without a column-weight cap on the DQI
reference instance \cite{dqidata}.}
\label{fig:scaling}
\end{figure}

Before decoding, the native matrix gives a measure of the
scope for local sparsification. A row addition \(r_i\gets r_i+r_j\)
saves \(2|\operatorname{supp}(r_i)\cap\operatorname{supp}(r_j)|
-\wt(r_j)\) nonzeros. For each target row we take the largest
positive saving allowed by the column-weight cap, or zero, and
divide their sum by the native edge count (Fig.~\ref{fig:scaling}).
The mean is 0.46--1.24\%
on uniform instances and 37.28--37.62\% on paired instances.
For comparison, in the original degree-optimized 50,000-clause
DQI instance \cite{dqidata}, an uncapped scan finds 14,293
improving moves among 974,407,440 ordered row pairs. The best
single move saves four of the 2,698,655 nonzeros and the same
sum of per-row savings is 0.24\% of the native edge count.
This degree-optimized instance has many four-cycles and a
mean row weight of \(2{,}698{,}655/31{,}216\approx86.5\),
compared with 6 in the synthetic ensembles. A source row of
weight 86 or 87 needs at least 44 shared columns to reduce
edge count. A four-cycle certifies only two shared columns.
The constituent moves are scored independently on the native
matrix, so their combined saving can differ.

\subsection{Industrial encoding and soft decoding}
\label{sec:industrial}

We tested the sparsest candidate on three thresholds of one
synthetic automotive integer program \cite{sabater2025}. Each
encoding has 408 variables and 1,001 clauses. Both BP1 and an
eight-round classical min-sum decoder used the same pair of
representations. Sparsification reduces the nonzero count from
2,239 to 2,181 and the BP1 core gate count by about 2\%.
The estimated BP1 \(J/G_1\) ratios span 0.97--1.07, and all three
intervals for the change in \(J\) include zero. Min-sum acceptance
increases by 2.8--3.1 percentage points. The thresholds have the
same check graph up to clause ordering, so the three acceptance
estimates for a given decoder and representation measure the same
underlying probability. Appendix~\ref{app:automotive} gives the
encoding, decoder settings and paired intervals.

\section{Discussion and conclusion}

Replacing \(A\) by \(UA\) sends each syndrome \(z\) to \(Uz\).
A decoder transported through \(U^{-1}\) recovers the same errors.
Running BP1 directly on \(UA\) can change which errors survive
postselection, and hence which amplitudes interfere at the final
Hadamards. The largest \(J/G_1\) gains come from the
synthetic ensemble constructed to contain repeated variable pairs.
The larger uniform ensemble gains 2--6\%, and the industrial BP1
ratios are close to one.

The two-query estimator lets us test whether a representation
selected for sparsity or acceptance per gate also improves
objective moments when enumeration is impractical. Acceptance
alone can miss changes in the accepted distribution, as in the
\(K_4\) example. In the tested pools, the simpler selectors capture
most observed gains, and sampling error can obscure small
differences in moment-based rankings.

\subsection{Limitations}

\paragraph{Instances and uncertainty.}
The paired ensemble tests a deliberately imposed structure.
The 50,000-clause reference contributes a local sparsity diagnostic
of 0.24\%. Whether this statistic predicts decoding gains and
how much broader searches could improve them are open for
general MAX-XORSAT families. Synthetic groups contain 20 matrices
each. The industrial rows are dependent threshold variants of
one synthetic program, with intervals for validation sampling
within each row. Reported intervals are pointwise. Simultaneous
claims across settings would require multiplicity adjustment.
The larger experiments estimate moments, leaving optimum-hit
probability at those sizes unresolved.

\paragraph{Decoder settings and costs.}
The BP1 comparisons fix \(\ell\) and \(T\) within each instance.
Independent tuning, longer runs, and alternatives such as BP
with ordered-statistics decoding could change the gains.
Robustness to the candidate generation parameters is open.
Full-circuit counts at small sizes include state preparation
and count arbitrary rotations as single logical gates.
At larger sizes, the core metric omits preparation, whose
cost grows with \(\ell\) in our construction. An end-to-end
comparison would need to include classical search and output
recovery, physical routing, and fault-tolerant synthesis.
The counts also leave the cost of additional workspace unpriced.
The selected circuit uses one or two more scratch qubits in 75 of
120 small-instance pairs (Sec.~\ref{sec:circuit}).

\paragraph{Decoder transfer.}
The classical min-sum experiment measures the encoded XOR
objective. It leaves the original ILP feasibility and the cost
of reversible min-sum unresolved. The representation changes
several graph properties at once, leaving the specific effect
of short cycles unresolved. The experiments compare
representations within DQI, whose structural limitations
\cite{anschuetz2025,apte2026} and specialized implementations
\cite{khattar2026} have been studied elsewhere.

\subsection{Code and data availability}
The experiment scripts are available at
\url{https://github.com/yushengyangchem/dqi-rep}.
The per-candidate records, seeds, row operations, and OpenQASM circuits
are archived on Zenodo at \url{https://doi.org/10.5281/zenodo.25174095}.
The automotive encoder revision is identified in
Appendix~\ref{app:automotive}. The 50,000-clause reference matrix is
\texttt{m50000n31216.tsv} in the data release of \cite{dqidata}.

\section*{Acknowledgements}
The authors acknowledge the use of artificial intelligence tools
for manuscript editing and assistance with research code.

\bibliographystyle{unsrt}
{\small\bibliography{references}}

\clearpage
\appendix
\section{Supplementary experiment results}

\begingroup
\setlength{\intextsep}{4pt}
\setlength{\abovecaptionskip}{6pt}
\begin{table}[H]
\centering
\caption{Mean Spearman rank correlations across 20 matrices in each
group. Each correlation compares exact candidate scores within a
matrix. The left pair uses \(p_{\rm opt}\) as the reference.
The right pair divides all scores by \(G_1\) and uses
\(p_{\rm opt}/G_1\) as the reference.}
\label{tab:selector-ranks}
\small
\begin{tabular}{lr rr rr}
\toprule
& & \multicolumn{2}{c}{Raw scores} & \multicolumn{2}{c}{Per core gate}\\
\cmidrule(lr){3-4}\cmidrule(lr){5-6}
Family & \(n\) & \(J\) & \(P_{\rm acc}\) & \(J/G_1\) & \(P_{\rm acc}/G_1\)\\
\midrule
Uniform & 8  & 0.601 & 0.519 & 0.681 & 0.640\\
Uniform & 10 & 0.663 & 0.516 & 0.778 & 0.715\\
Uniform & 12 & 0.672 & 0.583 & 0.765 & 0.713\\
Paired  & 8  & 0.678 & 0.572 & 0.815 & 0.762\\
Paired  & 10 & 0.755 & 0.582 & 0.851 & 0.798\\
Paired  & 12 & 0.729 & 0.615 & 0.829 & 0.773\\
\bottomrule
\end{tabular}
\end{table}

\begin{table}[H]
\centering
\caption{Exact optimum-hit efficiency \(10^3p_{\rm opt}/G_1\),
averaged over 20 matrices per group. The single-move selector
considers the native matrix and all admissible single row additions.
Sampled selectors use 512 trials per candidate.}
\label{tab:multistep-exact}
\small
\begin{tabular}{l rrr rrr}
\toprule
& \multicolumn{3}{c}{Uniform} & \multicolumn{3}{c}{Paired}\\
\cmidrule(lr){2-4}\cmidrule(lr){5-7}
Selector & \(n=8\) & \(n=10\) & \(n=12\) & \(n=8\) & \(n=10\) & \(n=12\)\\
\midrule
Original & 0.0576 & 0.0207 & 0.0073 & 0.0911 & 0.0236 & 0.0072 \\
One move: $P_{\rm acc}/G_1$ & 0.0665 & 0.0240 & 0.0083 & 0.1013 & 0.0283 & 0.0088 \\
Min. nonzeros & 0.0877 & 0.0297 & 0.0097 & 0.1589 & 0.0561 & 0.0170 \\
$P_{\rm acc}/G_1$ & 0.0890 & 0.0327 & 0.0102 & 0.1650 & 0.0570 & 0.0174 \\
$J/G_1$ & 0.0975 & 0.0324 & 0.0101 & 0.1715 & 0.0582 & 0.0174 \\
$M_4/G_1$ & 0.0924 & 0.0335 & 0.0101 & 0.1723 & 0.0583 & 0.0174 \\
Sampled $P_{\rm acc}/G_1$ & 0.0887 & 0.0333 & 0.0102 & 0.1661 & 0.0570 & 0.0173 \\
Sampled $J/G_1$ & 0.0859 & 0.0330 & 0.0091 & 0.1595 & 0.0570 & 0.0165 \\
Sampled $M_4/G_1$ & 0.0862 & 0.0327 & 0.0094 & 0.1638 & 0.0571 & 0.0165 \\
Oracle $p_{\rm opt}/G_1$ & 0.1091 & 0.0378 & 0.0108 & 0.1835 & 0.0611 & 0.0182 \\
\bottomrule

\end{tabular}
\end{table}

\begin{table}[H]
\centering
\caption{Ratios of mean \(J/G_1\) and \(M_4/G_1\) to their
respective means under acceptance-per-core-gate selection.
Each selector uses the same guided pool for a given instance.
The means use independent validation draws on 20 matrices per group.}
\label{tab:multistep-comparison}
\small
\begin{tabular}{lr rr rr rr}
\toprule
& & \multicolumn{2}{c}{Min.\ nonzeros}
  & \multicolumn{2}{c}{Select by \(J/G_1\)}
  & \multicolumn{2}{c}{Select by \(M_4/G_1\)}\\
\cmidrule(lr){3-4}\cmidrule(lr){5-6}\cmidrule(lr){7-8}
Family & \(m\) & \(J/G_1\) & \(M_4/G_1\) & \(J/G_1\) & \(M_4/G_1\)
& \(J/G_1\) & \(M_4/G_1\)\\
\midrule
Uniform & 128 & 1.001 & 1.002 & 0.980 & 0.979 & 0.979 & 0.977 \\
Uniform & 256 & 1.001 & 1.001 & 0.987 & 0.987 & 0.987 & 0.985 \\
Uniform & 512 & 1.000 & 1.000 & 0.987 & 0.993 & 0.973 & 0.970 \\
Paired & 128 & 1.001 & 0.998 & 0.988 & 0.984 & 0.989 & 0.986 \\
Paired & 256 & 1.000 & 0.997 & 0.998 & 0.992 & 0.992 & 0.996 \\
Paired & 512 & 0.996 & 0.994 & 0.991 & 1.006 & 1.003 & 0.997 \\
\bottomrule

\end{tabular}
\end{table}
\endgroup

\subsection{Check against the target-averaged moment}
For each of the two \(K_4\) representations, the verification code
computes \(J\) from the output probabilities for all 64 target
strings and compares their mean with the target average of
Eq.~\eqref{eq:moment}. For fixed \(H,D_H\) and shell weights
and uniform \(v\), the phase
\((-1)^{v^T(y+y'+e_j)}\) averages to zero unless \(y'=y+e_j\).
Counting each surviving undirected pair once gives
\[
 \overline J(H):=\mathbb E_v J(H,v)
 =\frac1m\sum_{j=1}^m\;\sum_{\substack{y\in S_H,\ y_j=0\\y+e_j\in S_H}}
 c_yc_{y+e_j}.
\]
Keeping only those partners in the estimator for \(J\) yields an
unbiased estimate of this target average.

\subsection{Precision across a candidate pool}
\label{app:precision}
Theorem~\ref{thm:estimator} bounds the variance for each candidate.
For a fixed pool of \(L\) representations, median-of-means estimates
with \(O(\epsilon^{-2}\log(L/\eta))\) independent trials per candidate
are all within additive error \(\epsilon\) with probability at least
\(1-\eta\). Chebyshev's inequality bounds the failure probability for
one block mean. Taking the median of independent blocks amplifies
confidence, and a union bound covers the pool. On this event an
estimated gap greater than \(2\epsilon\) certifies the ordering of
two candidates. Small relative errors for small moments require a
correspondingly smaller additive tolerance.

\section{Candidate generation}
\label{app:candidate-generation}

All synthetic searches use 16 random walks. Each walk has depth eight
at \(n=8,10,12\) and depth \(\min(32,\lfloor n/4\rfloor)\) at larger sizes.

\begin{algorithm}[H]
\caption{Candidate generation from the native parity-check matrix}
\label{alg:pool}
\small
\begin{enumerate}
\setlength{\itemsep}{2pt}
\setlength{\parskip}{0pt}
\item Start with \(A\). For \(n\le16\), enumerate ordered row
additions. For \(n>16\), make 48 one-step proposal calls from
\(A\) with the two selection rules below chosen with equal
probability. Retain matrices obeying the column-weight cap.
\item Start each random walk at \(A\). At each step, make eight
draws. For each draw,
sample a column uniformly. When its weight is at least two,
draw two of its rows with probability 0.85. Otherwise draw
two rows from the whole matrix. Use the drawn order for the
row addition. Discard moves that leave the matrix unchanged
or exceed the cap.
Alternate walks that choose the sparsest admissible proposal and
walks that choose uniformly among admissible proposals. Stay at
the current matrix if none survives. Save checkpoints at steps
2, 4, 8, 16, 32 and the final step when reached.
\item For guided search, run four additional descents from \(A\)
for at most \(\lfloor n/2\rfloor\) moves each. Enumerate admissible
strict edge reductions at each step. Choose the best move in the
first descent and sample uniformly from up to eight of the best
moves in the other three. Stop if no such move exists. Save
checkpoints at powers of two through 128 and the final matrix.
\item Deduplicate by matrix and retain the first row path for
each representation. Use this pool for every selector.
\end{enumerate}
\end{algorithm}

\paragraph{Classical replay times.}
On one AMD Ryzen 7 8745H core with Python 3.14, replaying the
\(m=512\) paired instance (seed 23372008) and the industrial
threshold-890 instance took 9.8 and 17.9 CPU seconds, respectively.

\section{Automotive encoding and validation}
\label{app:automotive}

We use the public nine-variable synthetic automotive integer
program and gadget encoder of \cite{sabater2025}, revision
\href{https://github.com/BCG-X-Official/dqi/tree/8456eaddb0033fa703c169c19ff264b51ccd0711}{8456eadd}.
For the nine binary decisions \(u_i\), the encoder uses the
constraint \(\sum_{i=1}^9 u_i<5\). The maximum feasible value of
the program's objective \(c^Tu\) is 1272.
We pass the lower bound \(L\) directly to the encoder's objective
comparator, which tests \(c^Tu\ge L\). The three bounds 890, 1144
and 1272 are the floors of 70\%, 90\% and 100\% of that optimum,
respectively. The upstream binary search tests whether a feasible solution
has integer objective strictly greater than a trial value \(\beta\).
Its inclusive lower bound is therefore \(L=\beta+1\).
Each encoded instance has \(n=408,m=1001\) and 2,239 nonzeros.
These are related threshold variants of one public mock
application. For each threshold, we keep the encoded target
\(v\) fixed across representations.
We evaluate \(\ell=4\), using a guided pool with four walks
of length 16 and the same guided descents and sample budgets
as in the larger synthetic experiment.

To test transfer on a graph selected independently of either
decoder, Table~\ref{tab:industry} compares the native \(A\) with
the same minimum-edge candidate \(H\) for both decoders.
The fixed-point flooding min-sum decoder runs for eight rounds.
It uses a prior in
\(\{4,8,12\}\), saturation at \(\pm32\), and a message
normalization factor in \(\{1,3/4\}\).
The parameters are selected by recovery on 1,024 separate
errors for each representation, and all three thresholds
select prior 8 and normalization \(3/4\) for the native and
minimum-edge matrices. Integer messages use floor rounding of
their magnitudes and hard decisions break ties toward zero.
Unit-degree checks use magnitude 32.

After reordering clauses, all three thresholds have the same
native matrix and the same minimum-edge matrix. The target signs
vary. Both decoders treat error positions symmetrically under this
reordering and use the same parameters across thresholds. Thus,
for each decoder and each representation, the underlying
\(P_{\rm acc}\) is identical at all three thresholds
(Eq.~\eqref{eq:prob}). Differences between its three estimates
reflect separate validation draws. The objective moment \(J\)
also depends on the target signs.

\begin{table}[htbp]
\centering
\caption{Industrial threshold variants. Both decoders compare
the native \(A\) with the minimum-edge candidate \(H\) in the
common pool. Each difference subtracts the native value from the
selected value within the indicated decoder. The BP1 ratio is
\([J(H,v)/G_1(H)]/[J(A,v)/G_1(A)]\).
Pointwise 95\% bootstrap intervals resample twenty paired blocks
of 500 validation draws within each threshold. Acceptance
differences are in percentage points (pp).}
\label{tab:industry}
\vspace{.4em}
\small
\setlength{\tabcolsep}{4pt}
\begin{tabular}{r c c c c}
\toprule
\multicolumn{5}{@{}l}{\textbf{BP1}}\\
Threshold & \(G_1(A)\to G_1(H)\) & \(P_{\rm acc}(A)\to P_{\rm acc}(H)\)
& \(J/G_1\) ratio & \(10^3\Delta J\)\\
\midrule
890 & \(27843\to 27277\) & \(0.427\to 0.436\) & \(0.97\;[0.85,1.04]\) & \(-0.66\;[-2.27,\phantom{-}0.21]\) \\
1144 & \(27845\to 27279\) & \(0.424\to 0.432\) & \(1.07\;[1.02,1.18]\) & \(\phantom{-}0.82\;[-0.05,\phantom{-}2.40]\) \\
1272 & \(27844\to 27278\) & \(0.423\to 0.430\) & \(0.97\;[0.83,1.04]\) & \(-0.61\;[-2.20,\phantom{-}0.23]\) \\
\midrule
\multicolumn{5}{@{}l}{\textbf{Min-sum}} \\
Threshold &  & \(P_{\rm acc}(A)\to P_{\rm acc}(H)\) & \(\Delta P_{\rm acc}\) (pp) & \(10^3\Delta J\) \\
\midrule
890 &  & \(0.541\to 0.572\) & \(3.06\;[2.85,3.28]\) & \(\phantom{-}0.75\;[\phantom{-}0.59,\phantom{-}0.90]\) \\
1144 &  & \(0.548\to 0.577\) & \(2.89\;[2.61,3.17]\) & \(\phantom{-}3.21\;[\phantom{-}0.77,\phantom{-}6.20]\) \\
1272 &  & \(0.535\to 0.563\) & \(2.79\;[2.62,2.96]\) & \(\phantom{-}1.23\;[-1.01,\phantom{-}4.12]\) \\
\bottomrule

\end{tabular}
\end{table}

At threshold 890, the BP1 estimate of \(J\) falls by 4.7\%, while
the min-sum estimate rises by \(0.75\times10^{-3}\).
Equal values of \(J\) give an efficiency ratio of
\(G_1(A)/G_1(H)\approx1.021\). At threshold 1144 the efficiency
interval lies above one while the BP1 \(\Delta J\) interval includes zero.
The native BP1 \(J\) estimates range from 0.0125 to 0.0167, with
single-arm standard errors of \((2.1\text{--}2.8)\times10^{-3}\)
on 10,000 validation draws. The min-sum \(\Delta J\) intervals are
above zero at the two lower thresholds.

\end{document}